\documentclass[11pt]{article}
\ifdefined\pdfsuppressptexinfo\pdfsuppressptexinfo=-1\fi

\usepackage[a4paper,margin=2.5cm]{geometry}
\usepackage[T1]{fontenc}
\usepackage[utf8]{inputenc}
\usepackage{CJKutf8}  %
\newcommand{\jp}[1]{\mbox{\begin{CJK}{UTF8}{ipxm}#1\end{CJK}}}  %
\usepackage{graphicx}
\usepackage{booktabs}
\usepackage{url}
\usepackage{authblk}
\usepackage{setspace}
\usepackage{array}
\newcolumntype{L}[1]{>{\raggedright\arraybackslash}p{#1}}
\newcommand{\ciAuditTHi}{1.1}
\newcommand{\ciAuditTLo}{0.0051}

\newcommand{\feedVersion}{20261026-ebd6f64c}

\newcommand{\nArrDepPairs}{497}
\newcommand{\nAuditAuthor}{50}
\newcommand{\nAuditAuthorAgree}{50}
\newcommand{\nAuditAdjudicated}{28}
\newcommand{\nAuditE}{152}
\newcommand{\nAuditEErr}{0}

\newcommand{\nAuditFiles}{20}
\newcommand{\nAuditFilesHuman}{3}
\newcommand{\nAuditH}{40}
\newcommand{\nAuditHErr}{0}

\newcommand{\nAuditItems}{752}
\newcommand{\nAuditN}{60}
\newcommand{\nAuditNErr}{2}

\newcommand{\nAuditT}{500}
\newcommand{\nAuditTErr}{1}

\newcommand{\nColumns}{21{,}868}
\newcommand{\nColumnsEmpty}{6{,}765}
\newcommand{\nColumnsTimed}{15{,}103}

\newcommand{\nCoordEstimated}{277}
\newcommand{\nCoordManualChecked}{7}
\newcommand{\nCoordPlace}{623}
\newcommand{\nCoordStation}{4{,}224}

\newcommand{\nEstimatedRows}{1{,}102}

\newcommand{\nFamFourItems}{2}

\newcommand{\nFamOneItems}{10}

\newcommand{\nFamThreeItems}{3}

\newcommand{\nFamTwoItems}{16}

\newcommand{\nFreqBoxes}{62}
\newcommand{\nFreqOnlyNotInFeed}{14}
\newcommand{\nFreqOnlySections}{96}
\newcommand{\nFreqSectionsEstimated}{10}
\newcommand{\nFrequencies}{231}
\newcommand{\nIntegratedRecords}{85{,}925}
\newcommand{\nIntegratedTrips}{9{,}923}

\newcommand{\nLedger}{4{,}431}

\newcommand{\nLineNamesRaw}{454}
\newcommand{\nLintFamilies}{4}
\newcommand{\nLintItems}{31}
\newcommand{\nMapPages}{2}
\newcommand{\nMergedSailings}{54}
\newcommand{\nMisprints}{17}

\newcommand{\nOffshore}{14}
\newcommand{\nOperatingDays}{177}
\newcommand{\nOtpMatchAligned}{269}
\newcommand{\nOtpMatchDefault}{256}
\newcommand{\nOtpMatchProvided}{262}
\newcommand{\nOtpSearches}{320}

\newcommand{\nPagesAgent}{163}
\newcommand{\nPagesHuman}{30}
\newcommand{\nPagesTotal}{195}
\newcommand{\nParentStations}{4{,}576}

\newcommand{\nPhysicalTrains}{699}
\newcommand{\nPrintedSailingTables}{12}
\newcommand{\nPrintedSailings}{145}
\newcommand{\nPyraptorDiffer}{8}
\newcommand{\nPyraptorFixed}{14}

\newcommand{\nPyraptorMatch}{276}

\newcommand{\nPyraptorNoRoute}{16}
\newcommand{\nPyraptorSample}{300}

\newcommand{\nRenumberRules}{81}
\newcommand{\nRoutes}{541}

\newcommand{\nRqExpectations}{25}
\newcommand{\nRqSearches}{175}
\newcommand{\nRqSearchesFound}{169}

\newcommand{\nScanPpi}{200}
\newcommand{\nScans}{193}
\newcommand{\nSegmentsChecked}{4{,}620}
\newcommand{\nSegmentsLong}{55}
\newcommand{\nSegmentsLongPlace}{34}
\newcommand{\nSegmentsLongStation}{21}
\newcommand{\nServiceFrequency}{393}
\newcommand{\nSheets}{1{,}672}
\newcommand{\nSingleStopTrips}{20}

\newcommand{\nSrcDiffLine}{1{,}786}
\newcommand{\nSrcHeader}{8{,}741}
\newcommand{\nSrcSameLine}{1{,}516}
\newcommand{\nSrcSection}{1{,}857}
\newcommand{\nSrcUncertain}{1{,}203}
\newcommand{\nStationNamesRaw}{4{,}107}
\newcommand{\nStopRows}{9{,}700}
\newcommand{\nStopTimes}{87{,}652}

\newcommand{\nStopTimesConverted}{992}
\newcommand{\nStops}{5{,}124}

\newcommand{\nTimeCells}{101{,}187}

\newcommand{\nTimepointOne}{85{,}770}
\newcommand{\nTimepointZero}{1{,}882}
\newcommand{\nTransfers}{2{,}592}

\newcommand{\nTrips}{10{,}080}

\newcommand{\nTripsPrinted}{9{,}849}

\newcommand{\nTripsTemplate}{231}

\newcommand{\nTripsTemplateSection}{169}
\newcommand{\nValidatorErrors}{0}

\newcommand{\nValidatorWarnings}{730}

\newcommand{\nValuesNotInFeed}{31}
\newcommand{\nValuesNotInFeedAlias}{12}
\newcommand{\nValuesNotInFeedConflict}{19}
\newcommand{\nVtwoAdded}{1{,}935}
\newcommand{\nVtwoArrDep}{2{,}184}
\newcommand{\nVtwoColShift}{134}

\newcommand{\nVtwoCorrected}{17{,}967}
\newcommand{\nVtwoCurrent}{84{,}224}
\newcommand{\nVtwoDigit}{1{,}774}

\newcommand{\nVtwoInitial}{85{,}433}

\newcommand{\nVtwoOther}{1{,}052}
\newcommand{\nVtwoPm}{5{,}061}
\newcommand{\nVtwoRemoved}{1{,}162}
\newcommand{\nVtwoRowShift}{4{,}665}
\newcommand{\nVtwoRowsAdded}{163}
\newcommand{\nVtwoRowsRemoved}{196}
\newcommand{\nVtwoSpurious}{1{,}535}
\newcommand{\nVtwoStationRenamed}{425}
\newcommand{\nVtwoWrong}{16{,}432}
\newcommand{\nWorkbooks}{178}
\newcommand{\nWorkbooksAgent}{162}
\newcommand{\nWorkbooksHuman}{16}
\newcommand{\pctAuditE}{0.0}
\newcommand{\pctAuditH}{0.0}
\newcommand{\pctAuditN}{3.3}
\newcommand{\pctAuditT}{0.2}
\newcommand{\pctCoordEstimated}{5.4}
\newcommand{\pctCoordPlace}{12.2}
\newcommand{\pctCoordStation}{82.4}

\newcommand{\pctOtpMatchAligned}{84.1}
\newcommand{\pctOtpMatchDefault}{80.0}
\newcommand{\pctOtpMatchProvided}{81.9}
\newcommand{\pctSrcDiffLine}{11.8}
\newcommand{\pctSrcHeader}{57.9}

\newcommand{\pctSrcSameLine}{10.0}
\newcommand{\pctSrcSection}{12.3}
\newcommand{\pctSrcUncertain}{8.0}
\newcommand{\pctVtwoAdded}{10.8}
\newcommand{\pctVtwoAddedOfCurrent}{2.3}
\newcommand{\pctVtwoArrDep}{12.2}
\newcommand{\pctVtwoArrDepOfCurrent}{2.6}
\newcommand{\pctVtwoColShift}{0.7}
\newcommand{\pctVtwoColShiftOfCurrent}{0.2}
\newcommand{\pctVtwoDigit}{9.9}
\newcommand{\pctVtwoDigitOfCurrent}{2.1}
\newcommand{\pctVtwoOther}{5.9}
\newcommand{\pctVtwoOtherOfCurrent}{1.2}
\newcommand{\pctVtwoPm}{28.2}
\newcommand{\pctVtwoPmOfCurrent}{6.0}
\newcommand{\pctVtwoRemoved}{6.5}

\newcommand{\pctVtwoRowShift}{26.0}
\newcommand{\pctVtwoRowShiftOfCurrent}{5.5}
\newcommand{\pctVtwoSpurious}{1.8}
\newcommand{\pctVtwoWrong}{19.5}
\newcommand{\verGtfsKit}{13.0.1}
\newcommand{\verOtp}{2.10.0}
\newcommand{\verPartridge}{1.1.2}
\newcommand{\verValidator}{8.0.1}

\title{A dataset of scheduled railway and ferry services\\
from Japan's 1925 national timetable}

\author[1]{Hiroki Ouchi}
\author[2]{Shota Yamamoto}
\affil[1]{Division of Information Science, Graduate School of Science and
Technology,\protect\\ Nara Institute of Science and Technology (NAIST), Ikoma, Nara,
Japan.\protect\\ ORCID: 0009-0006-5676-8950. Email: hiroki.ouchi@is.naist.jp (corresponding author)}
\affil[2]{Department of Geography, Graduate School of Urban Environmental
Sciences,\protect\\ Tokyo Metropolitan University, Hachioji, Tokyo, Japan.\protect\\
ORCID: 0009-0009-1319-9876. Email: yamamoto@mapmap.tokyo}

\date{}

\begin{document}

\maketitle

\section*{Abstract}

Historical railway datasets typically describe infrastructure. However, few datasets contain train services, with their travel times, frequencies, and connections.
In this work, we present \emph{Japan1925-GTFS}, a dataset of rail, tramway, and ferry services printed in Japan's national timetable of April 1925.
It covers Japan, Korea, and Taiwan, with connecting services in China and the Russian Far East.
The dataset consists of three linked layers: a transcription that keeps the information as printed, normalized records of the services, and a General Transit Feed Specification (GTFS) feed of about 10,000 scheduled trips.
We built the dataset through human-AI collaboration: a human transcriber and large language model agents followed one written standard, and all transcribed pages received automated checks and human review.
Every normalized record and GTFS stop time can be traced to its source page, and its fields show whether each value was printed, inherited, or estimated.
The dataset can be used to compute travel times and accessibility, study transport and economic history, and compare historical and present services.

\section*{Background \& Summary}

Reconstructing movement in the past requires more than knowing where transport links existed.
While these links show which places were connected, it remains unclear when trains ran, how long a journey took, and which transfers a traveler could make.
Addressing these questions requires the schedules of transport services: their departure and arrival times, their frequencies, and the transfers between them.

Such schedules of transport services are rarely included in historical railway datasets.
Instead, these datasets record where railway networks existed and how they changed over time, typically as geographic information system (GIS) data~\cite{kaim2020,yamasaki2025}.
Present-day schedule data, by contrast, are machine-readable and support large-scale analyses of public transportation networks~\cite{gallotti2015,kujala2018,hsr2022,italy2026}.
Many of these data are published in a standard format, the General Transit Feed Specification (GTFS)~\cite{kujala2018,gtfsref}.
Creating comparable historical datasets is harder because researchers must first extract the schedules from printed documents.
Some studies have nevertheless built schedule data from past timetables. For example, a recent study of the German rail network semi-automatically digitized timetables from 1990 and 2020 and used them to trace changes in travel times between city regions~\cite{moser2023}.
Historical GTFS datasets have also been reconstructed for individual cities, such as Sydney from 1855 to 2015~\cite{rayaprolu2026} and Keijo (present-day Seoul) in 1936~\cite{kim2021}.
These reconstructions are part of a wider effort to rescue historical data from paper records~\cite{canada2026} and maps~\cite{itinere2025,sydney2023}.

\begin{figure}[htbp]
\centering
\includegraphics[width=\textwidth]{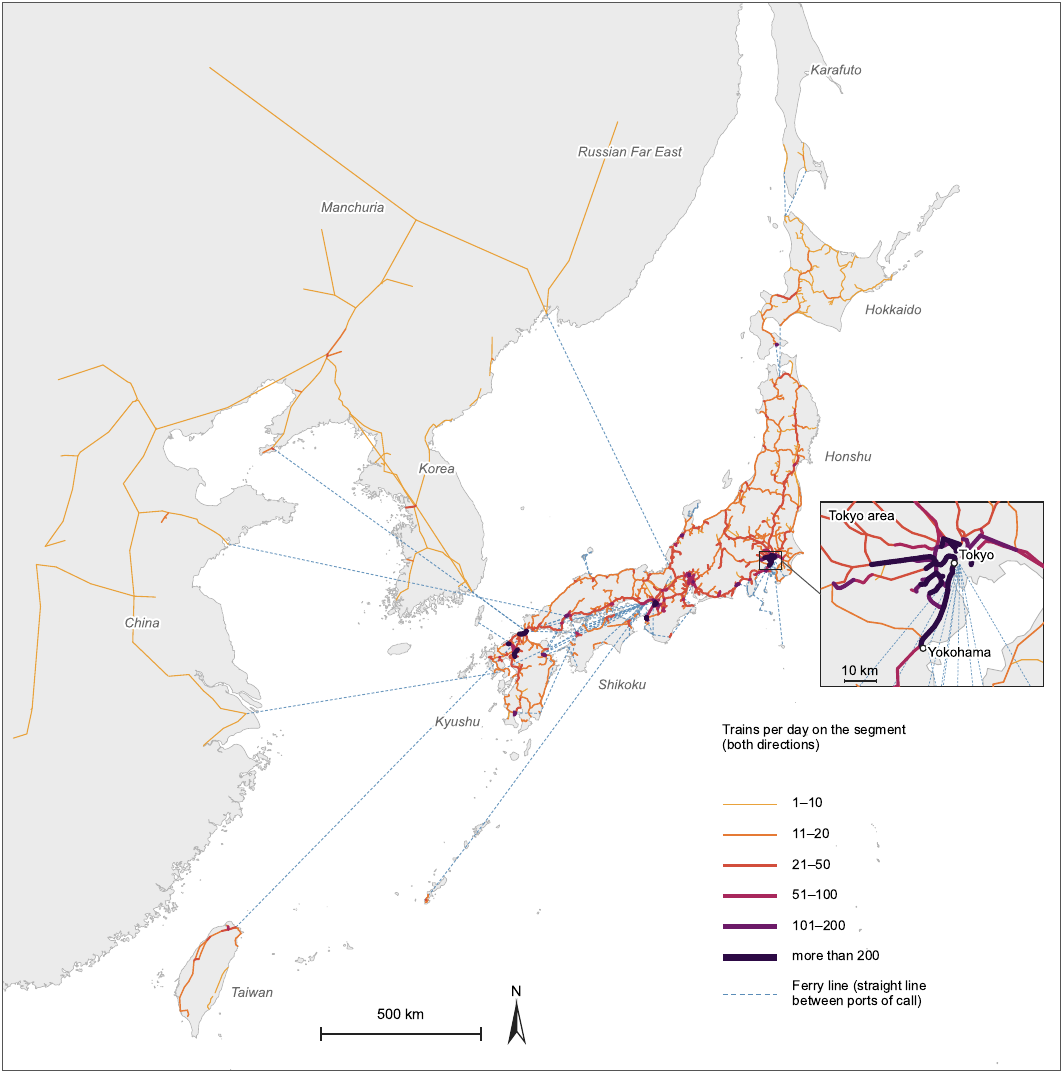}
\caption{The network of April 1925 as reconstructed in our dataset. The number of trains per day on each segment between neighboring stops includes trains that pass without stopping and trips implied by headways. Every trip is counted as daily.}
\label{fig:overview}
\end{figure}

In this work, we present \textbf{Japan1925-GTFS}~\cite{dataset}, a dataset reconstructed from Japan's national timetable of April 1925.
We systematically transcribed its \nScans{} timetable pages, which print railway, tramway, and ferry services.
The timetable covers Japan proper (the home islands, including Hokkaido), Korea, Taiwan, and Karafuto (southern Sakhalin), which were then under Japanese rule. It also lists connecting services in Manchuria, China, and the Russian Far East.
Station names and regional labels are those of 1925 and should not be read as present-day geographical or political designations.
The coverage of the dataset is determined by the services printed in the source rather than by present-day boundaries.
Figure~\ref{fig:overview} maps the reconstructed network and shows how scheduled service frequency varied across it.

Our dataset consists of three linked layers.
The first, a source-faithful transcription, preserves the names, times, and other service information as printed.
The second, the integrated layer, combines information about the same train from different printed tables. It holds one normalized record for each stop of a trip (one run of a train on one line).
The third, a GTFS feed (a set of text files in the GTFS format), makes the reconstructed services accessible to existing software for journey planning, network analysis, and visualization.
Alongside the feed, derived tables preserve historical information that the feed does not carry, such as through trains (trains that continue from one line onto another) and operating-day restrictions.
Table~\ref{tab:comparison} situates our dataset in relation to existing historical railway datasets, timetable reconstruction studies, and contemporary transport datasets.

\begin{table}[htbp]
\centering
\caption{Comparison of our dataset with historical railway datasets, timetable reconstruction studies, and contemporary transport datasets.}
\label{tab:comparison}
\footnotesize
\setlength{\tabcolsep}{3pt}
\begin{tabular}{L{2.5cm}L{3.5cm}L{1.5cm}L{2.4cm}L{2.9cm}L{1.7cm}}
\toprule
Work & Coverage & Period & Primary source & Unit of record & Format \\
\midrule
Kaim \emph{et~al.}~\cite{kaim2020} & Railways of Galicia and Austrian Silesia & 1847--1914 & Historical maps,
atlases, and OpenStreetMap & Railway lines & GIS shapefile \\\addlinespace[4pt]
Moser \emph{et~al.}~\cite{moser2023} & Railways of Germany and its surroundings & 1990, 2020 & Archived and current
timetables & Travel-time networks & Not stated \\\addlinespace[4pt]
Gallotti \& Barthelemy~\cite{gallotti2015} & Public transport in Great Britain & 2010 & Born-digital
timetables & Timed links & CSV \\\addlinespace[4pt]
Kujala \emph{et~al.}~\cite{kujala2018} & Public transport in 25~cities & 2014--2017 & GTFS feeds & Trips and
stop times & GTFS \\\addlinespace[4pt]
Wu \emph{et~al.}~\cite{italy2026} & Railways of Italy & 2024 & Operation records & Train
runs & CSV \\\addlinespace[4pt]
Rayaprolu \emph{et~al.}~\cite{rayaprolu2026} & Buses, trains, and trams in Sydney & 1855--2015 & Historical
records and archived routes and timetables & Routes and schedules & GTFS \\\addlinespace[4pt]
Kim \emph{et~al.}~\cite{kim2021} & Trams and buses in Keijo (Seoul) & 1936 & Route map and
schedules & Routes and schedules & GTFS \\\addlinespace[4pt]
\textbf{This work} & \textbf{Railways and ferries of Japan and neighboring areas} & \textbf{1925} & \textbf{Printed national timetable}
& \textbf{Trains, ferries, and stop times} & \textbf{GTFS} \\
\bottomrule
\end{tabular}
\end{table}

Turning historical timetables into such a dataset involves four difficulties that rarely arise with modern digital timetables.
First, printed tables vary in layout, and a single table often combines several lines and directions.
All pages were therefore transcribed under one written standard, with rules for each layout.
Second, the same train is often printed more than once, sometimes with different values or without a number. A through train may also take a new number at a line boundary.
Integration combines these repeated printings so that, with few exceptions, one trip per train remains. A derived table links the trips of each through train.
Third, tables that cross borders switch among three time systems, and many urban services are given only by their frequency.
Times are converted to Japan time, and frequency-based services are represented as GTFS frequencies.
Fourth, stations are hard to identify and locate. Many different stations share a name, the same name appears in both old and modern character forms, and the source gives no coordinates.
Each station--line pair therefore becomes a stop, and station names are normalized without altering the transcription. Coordinates come with their sources and with classes that show how certain each position is.
In all four cases, we keep the original transcription separate from later normalization and document how each value was obtained.
Because published records retain links to their place in the source, users can distinguish information recorded in the source from interpretations and estimates introduced during data construction.

We assessed data quality through \nLintItems{} automated consistency checks, a human review of all \nScans{} transcribed pages against the scans, and a random-sample assessment of the transcription before release. In this assessment, \nAuditTErr{} of \nAuditT{} sampled cells with a time differed from the source.
The GTFS feed was also tested with standard validation and journey-planning software.

By adding scheduled travel times, service frequencies, and connection information to historical transport networks, our dataset supports research that cannot be conducted using infrastructure data alone.
For example, researchers can compute how long a journey between two places took, including transfers. From these times, they can measure accessibility, such as the number of places reachable within a given time. They can also study how transport linked markets and affected regional economies. Earlier studies addressed this question with data on railway networks~\cite{donaldson2016,donaldson2018}. In addition, researchers can examine scheduled connections across colonial-era transport networks and compare historical and present-day services in a common data format.
Our dataset does not by itself show how people traveled or how transport affected economic development. Instead, it provides documented, traceable evidence for studying these questions.

\begin{figure}[htbp]
\centering
\includegraphics[width=\textwidth]{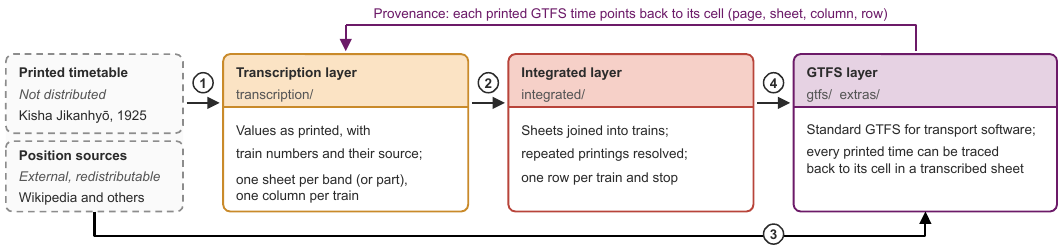}
\caption{Overview of the dataset and its construction process. The numbered arrows are the four steps described in Methods: (1) transcription and train identification, (2) normalization and integration, (3) coordinates, and (4) GTFS representation and derived tables.}
\label{fig:pipeline}
\end{figure}

\section*{Methods}

We produced the dataset in four steps (Figure~\ref{fig:pipeline}).
Transcription and train identification produce the transcription layer.
Normalization and integration convert it into the integrated layer, with one record per stop of a trip.
Because the source prints no coordinates, positions are then supplied for every stop.
Finally, GTFS representation produces the GTFS layer and derived tables for information that the feed does not carry.
Provenance and quality control apply to every step and are described at the end of this section.

\begin{figure}[tp]
\centering
\includegraphics[width=0.7431\textwidth]{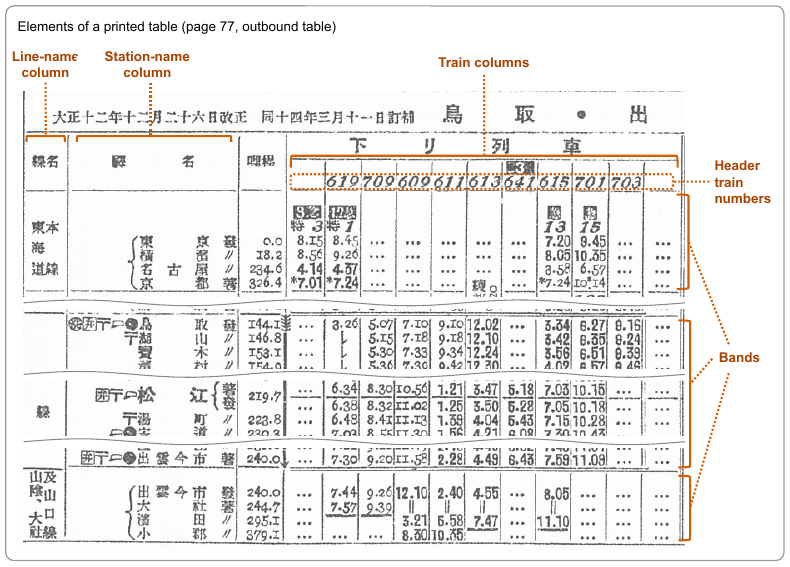}
\caption{Elements of the printed tables and their terms. Crop from the 2022 facsimile reprint (1925 content, public domain).}
\label{fig:terms}
\end{figure}

We use the following terms. Figure~\ref{fig:terms} shows the main ones on a printed table.

\begin{itemize}
\setlength{\parskip}{0cm}
\setlength{\itemsep}{0.1cm}
\item A \emph{table} is one timetable printed under its own title. A \emph{band} is a block of rows within a table, showing the trains of one line, or of one stretch of a line, in one direction.
\item A \emph{detailed table} prints the trains of a line, or of a stretch of it, with all their stations; the same trains may be repeated elsewhere in condensed form (see Repeated printings below).
\item A \emph{train column} holds the times of one train within a band. A \emph{sheet} is the transcription of one band, or of one part of a band that is divided across sheets. When several bands share the columns printed down a table, one \emph{printed column} holds a train column of each band.
\item A \emph{line} is a railway, tramway, or ferry line as named in the line-name column of the source, and a \emph{station} is a stopping place printed in the station-name column, including ports and tram stops.
\item A \emph{train} is one scheduled run, identified in the source by its number on each line or, where no number is printed, by its column. Ferry sailings are treated in the same way. A \emph{through train} continues in one printed column across a line boundary (see Derived tables below).
\item In GTFS, a \emph{route} represents a named line, or one of its physically separate parts. A \emph{trip} is one train on one line in one direction, even if that train is printed in several tables. A \emph{stop} is one station--line pair, and a \emph{stop time} records a trip's arrival and departure at one stop. A \emph{template trip} carries the stop sequence of a service that the source gives only by its headway, the interval between successive departures.
\end{itemize}

\subsection*{Source and scope}

The primary source is \emph{Kisha Jikanhy\={o}} (``Steam Train Timetable''; vol.~1, no.~1, April 1925), compiled by the Traffic Bureau of the Ministry of Railways and published by the Japan Travel Culture Association~\cite{kawai2009,ndl1925}.
This first issue began the nationwide timetable that later became the JTB Timetable~\cite{kawai2009}.
We used a facsimile reprint published by JTB Publishing in 2022~\cite{jtb2022}. We scanned its reproduced pages at \nScanPpi{} pixels per inch and transcribed only the 1925 timetable pages.
Page numbers are those printed in the 1925 volume, which the reprint preserves.
The original issue was published in 1925 under the name of an organization.
Even under the longest term that Japanese law provides for such works, 70 years from publication (Article 53 of the Copyright Act), its copyright expired by the end of 1995 at the latest.
The 1925 content is therefore treated as being in the public domain.
The published dataset does not redistribute the page scans or the editorial material added in the reprint.

The transcription covers the \nScans{} timetable pages, pages 1--\nPagesTotal{} except the \nMapPages{} map pages (pp.~33 and 44).
It includes all tables of railway, tramway, and ferry services, among them the bands that repeat or link trains printed in detail elsewhere.
Services described only by their first and last departures and headways (frequency-only services) were transcribed separately as source text.
Covers, advertisements, and other front and back matter were not transcribed, nor were the motor-bus timetables printed after page~\nPagesTotal{} and the index of railways and stations that follows them.
Fares, ship specifications, and mileages (printed distances along each line) are not included in the service records. The mileages were transcribed separately to locate stops and check consistency, but they are not published.
The geographical scope follows the services printed in the volume: Japan proper, Korea, Taiwan, and Karafuto, and connecting services in Manchuria, China, and the Russian Far East.

\subsection*{Transcription and train identification}

\paragraph{Overview of the transcription process.}
We organized the transcription as a human-AI collaboration: a human transcriber and large language model (LLM) agents divided the pages between them.
The human transcriber and the agents followed one written transcription standard and transcribed the pages into workbooks of one format.
The human transcriber, who later also served as the checker (see Human verification below), transcribed \nPagesHuman{} pages (pp.~1--22 and 178--185) between 19 January and 22 February 2026, in 77 hours. The transcriber produced \nWorkbooksHuman{} workbooks, each a spreadsheet file holding one or two pages.
During this period, the first author and the human transcriber built and revised the standard through frequent exchanges.
The agents then transcribed the remaining \nPagesAgent{} pages in \nWorkbooksAgent{} workbooks between March and August 2026.
In total, the transcription comprises \nWorkbooks{} workbooks and \nSheets{} sheets.

\paragraph{Initial transcription by LLM agents.}
The LLM agents operated through Claude Code (Anthropic)~\cite{claudecode}.
In the initial transcription, we used Claude Opus 4.6~\cite{opus46card}, Claude Opus 4.7~\cite{opus47card}, and Claude Opus 4.8~\cite{opus48card} in turn between March and June 2026, and Claude Opus 5~\cite{opus5card} in August 2026.
From August 2026, we also used Claude Opus 5 for other tasks, such as checking the transcription against the scans and developing the processing code.
From September 2026, we used Claude Opus 5.5~\cite{opus55card} and Claude Fable 5.1~\cite{fable51card} for these tasks.
The agents followed the same written transcription standard and produced the same workbook format as the human transcriber.
Their outputs were treated as initial transcriptions subject to verification.
The first author determined the transcription standard, resolved unclear readings by consulting the printed facsimile, approved changes to the processing rules, and made the final decisions on the published data.
Both human- and agent-produced workbooks underwent automated checks and human review, as described under Provenance and quality control below.
The quality of the resulting dataset is assessed in Technical Validation, not inferred from who transcribed each page.

\begin{figure}[htbp]
\centering
\includegraphics[width=0.4637\textwidth]{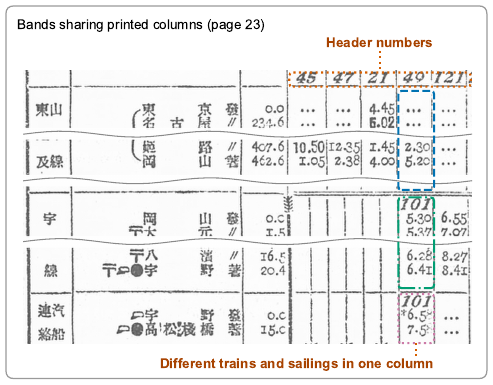}
\caption{Three bands sharing the printed columns, shown on the scan. One printed column carries train 49, train 101, and sailing 101.}
\label{fig:sheets}
\end{figure}

\paragraph{Sheet organization.}
Each sheet preserves the organization of its printed band, which holds the trains of one line in one direction.
Each band of a table (Figure~\ref{fig:terms}) is a separate sheet, as is each part of a band that is divided across sheets.
Bands that share the same printed columns are also separate sheets, although one printed column can then carry a train of each band (Figure~\ref{fig:sheets}).
Two other layouts also yield one sheet per direction. In some tables, one station column serves both directions: it is read downward for one direction and upward for the other. Y-junction tables show a common stretch that continues into two branches.
Within a sheet, metadata rows record the source and the train identification of each column and are followed by station rows.
Each train column is transcribed as four spreadsheet columns (departure time, departure a.m./p.m.\ indicator, arrival time, and arrival a.m./p.m.\ indicator), because the source distinguishes p.m.\ times only by bold numerals. Empty train columns are retained to preserve alignment with the printed table.
In total, the transcription holds \nTimeCells{} cells with a time in \nColumns{} train columns, of which \nColumnsTimed{} contain times. It also preserves \nLineNamesRaw{} line names and \nStationNamesRaw{} station names as printed.

\paragraph{Source-faithfulness.}
The transcription preserves the information in the printed tables, rather than reproducing their visual layout.
Printed names, old character forms, times, and apparent errors are preserved.
Values that appear erroneous are transcribed as printed. We note our doubts about such values in working records. Any normalization is done later, during integration.
Clear misprints whose intended values could be established unambiguously are an exception: they were corrected, and their original readings are kept in a separate correction table.
When a digit could not be read with certainty in the scans (3, 8, and 9 in bold type are often alike), we adopted the reading that agrees with the neighboring trains and with other pages that print the same train.
\emph{Transfer marks} (symbols printed beside a time to show that passengers change trains there) and \emph{terminal marks} (underlines at the last station of a train) are not transcribed. Only the numeric time is kept, and markers meaning ``does not run on this stretch'' become empty cells.
Notes printed vertically inside a table are copied into the notes row, although not all such notes have been transcribed.

\paragraph{Train-number assignment.}
Train numbers identify each train within a line. The source, however, prints them in different places: in the column header, at the first row of a band after renumbering at a line boundary (Figure~\ref{fig:sheets}), or not at all.
For columns containing time values, numbers are assigned in a fixed order of priority: (1)~a number explicitly printed at the beginning of the band (\texttt{explicit\_section}, where ``section'' in the value names means a band); (2)~a number printed in the column header (\texttt{explicit\_header}); (3)~a number inherited from another sheet of the same line and direction, preferentially from the nearest preceding sheet (\texttt{inherited\_same\_line}); (4)~a number inherited from a different line within the same printed table (\texttt{inherited\_diff\_line}); and (5)~otherwise \texttt{uncertain}.
Each inherited number is copied from another sheet of the same workbook, where the same printed column shows the number.
Columns without time values leave the number and its provenance field empty.
Table~\ref{tab:provenance} gives the distribution of these values.
During integration, the line name, direction, and train number together identify the records of the same train.

\begin{table}[htbp]
\centering
\caption{Number of train columns with times, by source of the train number.}
\label{tab:provenance}
\small
\begin{tabular}{lrr}
\toprule
\texttt{trip\_num\_source} & Count & \% \\
\midrule
\texttt{explicit\_section} & \nSrcSection{} & \pctSrcSection \\
\texttt{explicit\_header} & \nSrcHeader{} & \pctSrcHeader \\
\texttt{inherited\_same\_line} & \nSrcSameLine{} & \pctSrcSameLine \\
\texttt{inherited\_diff\_line} & \nSrcDiffLine{} & \pctSrcDiffLine \\
\texttt{uncertain} & \nSrcUncertain{} & \pctSrcUncertain \\
\bottomrule
\end{tabular}
\end{table}

\subsection*{Normalization and integration}

Integration converts the transcription sheets into normalized service records.
It joins the records of each train for two reasons: a train printed in several bands is split across sheets, and the same train is often printed again on other pages.
Because all transformations follow transcription, the original readings remain available.

\paragraph{Time normalization.}
Printed 12-hour times are converted to the 24-hour format used by GTFS. When a trip continues past midnight, its times continue beyond 24:00. For example, 26:42 means 2:42 a.m. on the next day.
Some long-distance ferry services print the day of the week rather than the number of days after departure.
For these, the differences between the printed weekdays are converted into elapsed time. The resulting duration of the Tsuruga--Vladivostok service agrees with that printed in the shipping company's detailed table.

\paragraph{Time-system conversion.}
For services that cross borders, the volume prints times in three time systems: Japan time (UTC+9, used in Japan proper and Korea), South Manchuria and China coast time (one hour behind Japan time), and Harbin time (34 minutes behind Japan time).
The last offset follows from a footnote stating that South Manchuria and China coast time is 26 minutes behind Harbin time.
We converted times in the other two systems to Japan time whenever the source's notes give enough information about the difference.
The conversion affects \nStopTimesConverted{} stop times, and the provenance keeps the printed time system and the applied offset.
The source gives no time system for Taiwan, the Russian Far East, and foreign ports. Their times are kept as printed.
Taiwan, for example, used Western Standard Time (UTC+8) in 1925~\cite{ordinance1895}, but the volume does not identify the time system of its Taiwanese tables.
Because the feed specifies the Asia/Tokyo time zone, software reads these values as Japan time, although they may be local times.

\paragraph{Train identification and integration.}
Integration combines the sheets of each train into one trip by grouping them by line name, direction, and train number.
A set of \nRenumberRules{} documented renumbering rules handles trains whose number changes within a printed column.
For example, a column printed as train 688 continues beyond Maibara as train 88, as other tables in the volume corroborate. This column therefore yields two trips.
Columns with \texttt{uncertain} numbers instead receive provisional identifiers derived from their sheet and column position.
They are therefore never joined with other sheets, and their trips carry no train number in the feed.

\begin{figure}[htbp]
\centering
\includegraphics[width=\textwidth]{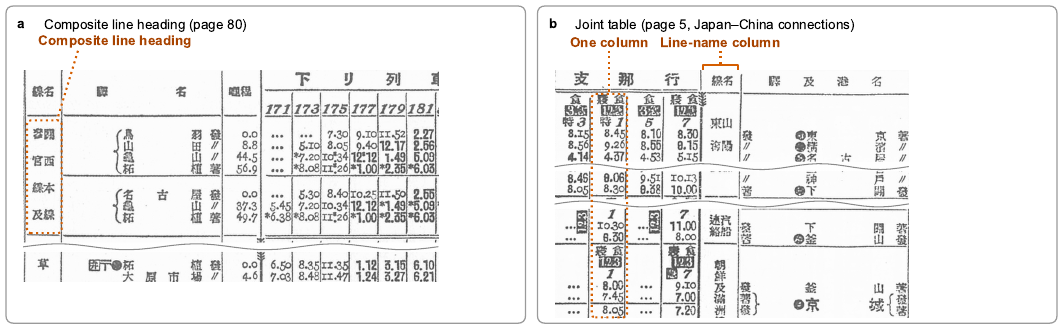}
\caption{Printings that integration divides or reconciles, shown on the scans. (a) One line-name cell, naming two lines, spans two bands. (b) One column of the joint table shows a journey over several lines.}
\label{fig:printings}
\end{figure}

\paragraph{Composite line headings.}
Some headings name two or more lines together, such as ``T\=okaid\=o and San'y\=o main lines.'' We call these \emph{composite line headings}. Trips printed under them are divided into their component lines at the boundary station.
Such a heading is often a single line-name cell that spans several bands (Figure~\ref{fig:printings}a).
The transcription writes the printed name on every band that it spans and leaves the division to this step.
The boundary station is identified from evidence in the transcription (the printed mileages and the stations of non-composite services).
Some headings cannot be divided at a single station. Their trips keep the composite name as one route. A band also keeps the composite name if it is the only record of a through train or of a printed time.

\paragraph{Repeated printings.}
A train is often printed in more than one place, and integration reconciles these printings into one trip.
We use \emph{printing} to mean one appearance of a train in a train column. A train may have several printings, in detailed tables, summary bands, connection bands, or joint tables.
A \emph{summary band} repeats in condensed form trains printed in detail on other pages, and a \emph{connection band} prints the connecting trains of other lines at the end of a line or at a junction.
A \emph{joint table} prints connecting railway and ferry services together. One column can therefore describe a journey across several lines (Figure~\ref{fig:printings}b).
During reconciliation, values that appear only in a summary or connection band are first copied into empty fields of the trip kept for that train.
A printing is then removed as a separate trip only if all its printed station-time values are represented by the retained records.
When printings disagree, the feed normally keeps the value of the detailed table or of the table that prints more stations on the same stretch.
The other value remains in the transcription and is reported in Technical Validation, together with the few transcribed values that the feed does not contain.

\paragraph{Separate arrival and departure rows.}
The volume prints some stations on two rows, one for the arrival and one for the departure.
We examined all \nArrDepPairs{} such pairs in the scans. Each pair was merged into one stop of a train unless a transfer mark shows that the rows belong to two trains, the rows are printed in separate columns, or the source marks one of them as an excerpt from another table.
Pairs of these three kinds were split into separate trips, or removed where they duplicated another printing.
A few pairs had already been resolved by the sheet organization or the renumbering rules.

\paragraph{Stop identity.}
Station names are normalized with a manually curated list of character variants, which links old and modern forms across the dataset.
Keeping the printed and the normalized forms in separate layers follows data-rescue practice~\cite{canada2026,hclim2023}.
To avoid merging different stations with the same name, such as \emph{Ochiai} in Hokkaido and \emph{Ochiai} in Karafuto, GTFS stops are defined by station name and line rather than by name alone.
In addition, a \emph{region tag} in angle brackets names the 1925 region of a station, as in \emph{Ochiai}~$\langle$Karafuto$\rangle$.
The tag is added to station names that occur on lines of more than one region and to a fixed list of major stations and ports in Korea, Manchuria, China, and the Russian Far East.
Because only these stations carry a tag, the tag distinguishes station names rather than classifying stations by region.
The 1925 region of each route is given in a derived table.
Coordinates and parent stations (groups of stops at one place) show which stops belong together. Parent stations are formed by combining the positions of stops with their normalized names.

\subsection*{Coordinates}

Because the source prints no coordinates, we assigned a position to each stop from redistributable sources or estimated it from neighboring stops. We recorded how each position was obtained.
Each stop is assigned one of three coordinate classes: \texttt{station} (the position of the station itself), \texttt{place} (a nearby village, district, harbor, or other representative location), or \texttt{estimated} (a position computed from neighboring stops, mostly by interpolation in proportion to the printed mileages).
In total, \nCoordStation{} stops (\pctCoordStation\%) have station positions, \nCoordPlace{} (\pctCoordPlace\%) place positions, and \nCoordEstimated{} (\pctCoordEstimated\%) estimated positions.
Station coordinates were compiled from Wikipedia articles with recorded revision identifiers (only the coordinates and the revision identifiers were taken), Wikidata, the National Land Numerical Information railway dataset (N02)~\cite{n02}, historical place-name records maintained by the National Institutes for the Humanities (NIHU) and the H-GIS Research Group~\cite{hgis}, and former topographic maps accessed through Konjaku Map on the Web~\cite{tani2017}.
Place coordinates were also taken from the \={O}aza and Ch\={o}me location reference data (representative points of present-day districts)~\cite{isj}, Wikipedia articles on towns, ports, or nearby present-day stations, GeoNames~\cite{geonames}, readings of former topographic maps, and, for selected landing places, the present-day map of the Geospatial Information Authority of Japan (GSI Maps)~\cite{gsimaps}.
To identify the village in which a station stood, we used the official list of stations as of May 1926 (December 1925 for Korea, Taiwan, Karafuto, and the South Manchuria Railway)~\cite{teishajo1926}.
Stations that moved after 1925 are placed at their 1925 position where station histories or former topographic maps record it.
Otherwise, a later station or a nearby place is used.
An automated check confirmed that almost every published coordinate comes from a redistributable source or from interpolation between such positions. The \nCoordManualChecked{} exceptions were accepted after a manual check.
The line geometry supplied for maps connects the published stop coordinates and does not reconstruct track alignments.
The coordinates are suitable for mapping and network-level analysis, but not for studies that require locations to be accurate within a few hundred meters.

\subsection*{GTFS representation and derived tables}

The normalized records are converted into a GTFS feed of nine standard files (\texttt{agency}, \texttt{calendar}, \texttt{feed\_info}, \texttt{routes}, \texttt{trips}, \texttt{stops}, \texttt{stop\_times}, \texttt{frequencies}, and \texttt{transfers}).
Table~\ref{tab:mapping} summarizes how the source information maps to these files.
The feed differs from the integrated layer in four ways.
First, the \nSingleStopTrips{} trips with only one timed stop are moved to a derived table, because a GTFS trip requires at least two stop times.
Second, some ferry tables print several dated sailings with identical times. In these tables, \nMergedSailings{} such sailings share the GTFS trip of another sailing of the same table.
Third, computed times and template trips are added.
Fourth, every stop time with a time has both an arrival and a departure time. When the source prints only one, the other repeats it, unless a through train continues in another table that prints the missing time.

\begin{table}[tp]
\centering
\caption{Mapping from source timetable content to GTFS files, with
deviations from contemporary GTFS conventions.}
\label{tab:mapping}
\footnotesize
\begin{tabular}{L{2.3cm}L{4.2cm}L{7.5cm}}
\toprule
GTFS file & Source information & Notes and deviations \\
\midrule
\texttt{agency} & --- & A single agency for the printed timetable; services are not assigned to their actual operators \\
\texttt{routes} & Line headings & One route per line name, split where
one name covers physically separate lines (\texttt{route\_long\_name});
\texttt{route\_type} 2 for railways and tramways, 4 for ferries;
template trips of headway boxes on separate routes; the 1925 region in a
derived table \\
\texttt{trips} & (line, direction, number) & \texttt{trip\_short\_name}
is the printed number; trips whose number is uncertain keep it empty \\
\texttt{stops} & Station rows & One stop per (name, line); region tags
in angle brackets; parent stations group stops at the same place \\
\texttt{stop\_times} & Printed times & 12-hour with a.m./p.m.\ converted
to 24-hour time; times in stated time systems converted to Japan time;
times beyond 24:00; \texttt{timepoint} $=0$ for times that are not printed \\
\texttt{calendar} & --- & One calendar entry for all trips, daily from 28 March to 30 April
1925 (calendar convention); non-daily services in derived tables \\
\texttt{frequencies} & Headway boxes; frequency-only services & Headway
and validity period on a template trip (\texttt{exact\_times} $=0$; departures at a
fixed minute of each hour or listed in a box use \texttt{exact\_times} $=1$) \\
\texttt{transfers} & --- & Transfer times between stops at the same or
neighboring places \\
\texttt{feed\_info} & --- & Publisher, version, and validity period \\
\texttt{shapes} & --- & Not included; a line layer for maps is supplied
outside the feed \\
Fares & Fare columns & Not modeled \\
\bottomrule
\end{tabular}
\end{table}

\paragraph{Operating calendars.}
The main GTFS feed assumes that every trip runs daily from 28 March to 30 April 1925. The period starts four days before April so that a trip that left in March can still be used when planning a journey on 1 April.
This convention gives software a consistent default but does not imply daily operation.
Non-daily services are identified in derived tables: dated sailings, sailings on set days, and irregular trains, which the source marks with the sign \jp{不} without printing their days.
From these tables, a script in the dataset generates a feed with the printed operating days.

\begin{figure}[htbp]
\centering
\includegraphics[width=0.5322\textwidth]{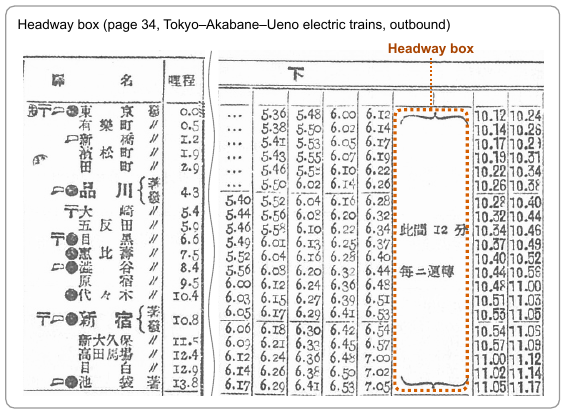}
\caption{A headway box spanning two bands of different lines: the T\=okaid\=o main line (\protect\jp{東海道本線}) up to Shinagawa (\protect\jp{品川}) and the Yamanote line (\protect\jp{山手線}) from Shinagawa.}
\label{fig:headway}
\end{figure}

\paragraph{Frequency-based services.}
Services that the source describes only by their headways, mainly urban railways and tramways, are represented by template trips and the headways in \texttt{frequencies.txt}. We do not create individual trips that the source does not print.
The stop times of a template trip give the running times, and the departures follow from the headway.
These services are of two types.
\emph{Headway boxes} are notes printed in place of train columns. They state that trains run at a fixed interval between the trains printed on either side (Figure~\ref{fig:headway}). They are represented by \nFreqBoxes{} template trips that copy the stop pattern of the preceding printed trip.
Frequency-only services, whose tables typically give the first and last departures, the headway, and the total journey duration, are represented by \nTripsTemplateSection{} template trips with intermediate times estimated in proportion to straight-line distances. This number includes one table on p.~36 that prints only a few trains with headway boxes between them.
For \nFreqSectionsEstimated{} frequency-only services, part of the information, mostly the journey duration, is estimated because the source does not print it or prints it inconsistently. A derived table marks these services as estimated.
Of the \nFreqOnlySections{} frequency-only services, \nFreqOnlyNotInFeed{} lack the information needed for GTFS, but their source text is retained in the dataset.

\paragraph{Computed stop times.}
The GTFS field \texttt{timepoint} marks times as exact or approximate. In this feed, stop times with a printed time are marked as exact and all others as approximate.
Of the \nTimepointZero{} stop times with \texttt{timepoint} $=0$, \nEstimatedRows{} are computed values: terminal arrivals in tables that print only departures, and times interpolated within frequency-only services.
These values are listed with their basis in a derived table. The other stop times with \texttt{timepoint} $=0$ belong to template trips.

\paragraph{Parent stations and transfers.}
Stops are grouped into parent stations when their positions are close and their station names match after region tags are removed and character variants are normalized.
Stops of different names at almost the same position are also grouped, whereas stops of the same name whose positions indicate distinct places, such as a railway station and a port, remain separate.
Walking transfers are generated between nearby parent stations at an assumed walking speed.
Transfers within a parent station take zero minutes, because the source itself prints connections with no time between arrival and departure.
Because parent stations and walking times are computed from the published coordinates, walking times are approximate where a stop has a \texttt{place} position.

\paragraph{Derived tables.}
Derived tables hold the information that the feed does not include: through trains, non-daily operating patterns, dated sailings, service-frequency descriptions, train attributes, and the 1925 region of each route. Each table refers to the feed's records by their identifiers.
The table of through trains links the trips of a train that continues in the same printed column across a line boundary.
A continuation is recognized only where the source shows it without a transfer or terminal mark.
Boundaries involving ships, separate printed columns, and ambiguous cases are treated as transfers. Train numbers and temporal continuity alone are not taken as evidence of a continuation.
GTFS can link trips operated by the same vehicle, so that travelers can stay on board (\texttt{transfer\_type} 4 in \texttt{transfers.txt})~\cite{gtfsref}. The source, however, shows only that a train continues in the same column, not which vehicles run through. The links are therefore kept in this table rather than in the feed.
In total, the table of through trains identifies \nPhysicalTrains{} trains, the operating-day table identifies \nOperatingDays{} non-daily trips, and the sailing table records \nPrintedSailings{} dated sailings from \nPrintedSailingTables{} ferry tables.

\begin{table}[htbp]
\centering
\caption{Contents of the published dataset.}
\label{tab:package}
\footnotesize
\begin{tabular}{L{4.4cm}L{6.6cm}L{3.2cm}}
\toprule
Path & Contents & Records \\
\midrule
\texttt{gtfs/} & GTFS feed (9 files; no \texttt{shapes}) & \nTrips{} trips;
\nStopTimes{} stop times \\
\texttt{extras/} & Tables keyed by the GTFS identifiers: & \\
\quad\texttt{trip\_source.csv} & Source sheets, original key, and
number provenance of each trip & \nTrips{} \\
\quad\texttt{stop\_time\_source.csv} & Page, sheet, column, and row of
each time; printed time system & \nStopTimes{} \\
\quad\texttt{stop\_coord\_source.csv} & Coordinate class, method,
source, and identifier of each row of \texttt{stops.txt} & \nStopRows{}
(\nStops{} stops and \nParentStations{} parent stations) \\
\quad\texttt{estimated\_stop\_times.csv} & Computed times with their
basis & \nEstimatedRows{} \\
\quad\texttt{misprint\_corrections.csv} & Clear misprints corrected in
the transcription, with the printed and corrected values and the reason &
\nMisprints{} cells \\
\quad\texttt{stop\_name\_variants.csv} & Each stop name in modern
character forms, with its printed spellings, for search & \nStopRows{} \\
\quad\texttt{single\_stop\_trips.csv} & Printed times of trips with
one timed stop & \nSingleStopTrips{} trips \\
\quad\texttt{physical\_trains.csv} & Through trains across line
boundaries (``physical trains'' in file and field names) & \nPhysicalTrains{} trains \\
\quad\texttt{operating\_days.csv} & Non-daily services & \nOperatingDays{}
trips \\
\quad\texttt{printed\_sailings.csv} & Dated sailings & \nPrintedSailings{}
sailings \\
\quad\texttt{trip\_attributes.csv} & Train type and facilities & Per
trip of the integrated layer \\
\quad\texttt{service\_frequency.csv} & Operating frequency of ferries &
\nServiceFrequency{} \\
\quad\texttt{frequency\_box.csv}, & Source text and reading of
frequency-based services & 3 tables \\
\quad\texttt{frequency\_sections.csv}, & & \\
\quad\texttt{frequency\_only.csv} & & \\
\quad\texttt{route\_region.csv} & 1925 region of each route &
\nRoutes{} \\
\quad\texttt{route\_lines.geojson} & Straight-line drawing of each
line for maps & Per line name with printed trips \\
\texttt{examples/} & Journey planner (Python standard library), a
gtfs-kit script, and OpenTripPlanner configuration files with a query
script & 3 scripts \\
\texttt{tools/} & Printed-days variant and route-search network (Python
standard library) & 2 scripts \\
\texttt{README.md}, \texttt{DETAILS.md}, \texttt{KNOWN\_ISSUES.md}, \texttt{LICENSE} &
Overview, details of every file and column, known issues, and license terms, each with a
Japanese translation (\texttt{*.ja.md}; the English versions prevail) & --- \\
\texttt{transcription/} & Transcription workbooks with
train numbers and their provenance, the same content as one long CSV, and
the workbooks before number assignment & \nWorkbooks{} workbooks \\
\texttt{integrated/} & Normalized stop times, trips, and stations
(without coordinates) & \nIntegratedRecords{} records \\
\bottomrule
\end{tabular}
\end{table}

\subsection*{Provenance and quality control}

Every record carries its provenance. Two mechanisms controlled quality: automated consistency checks of the transcription and the integrated records, and human verification of the transcription against the scans.

\paragraph{Record-level provenance.}
Records are linked across the three layers by explicit identifiers.
Each sheet has a \texttt{table\_id} that gives its source page, table, and position within the table, and each train column is identified by its position within the sheet.
The line name, direction, and train number together identify which transcription records belong to the same GTFS trip.
Every normalized record and GTFS stop time can therefore be traced back to its place in the source (see Data Records).
The published data also record how each value was obtained.
Each trip records how its train number was obtained (\texttt{trip\_num\_source}).
Each stop time records its transcription cell and whether each of its times is printed, copied, computed, or part of a template trip. When a time was converted, it also records the printed time system and the offset applied.
Each stop records how its position was obtained (\texttt{coord\_class}) and, where available, a versioned identifier of its source.

\paragraph{Automated consistency checks.}
A suite of \nLintItems{} automated checks in \nLintFamilies{} families was applied to the transcription and the integrated records (Technical Validation).
These checks and the processing code were developed with the LLM agents.
After each integration run, the outputs were also checked for lost transcription values, temporal inconsistencies, and unresolved warnings.
Every warning was examined against the scans.
Values confirmed as printed and warnings found to be false positives were recorded, with the reason, in a suppression list.

\paragraph{Human verification.}
The checker compared the transcription with all \nScans{} page scans between June and September 2026.
Proposed corrections were checked against the source before being applied, and revised outputs were reviewed again.
For the \nPagesHuman{} pages that the checker had transcribed, this review was not independent of transcription.
These pages were therefore additionally assessed through automated checks, agent comparisons against the scans, and decisions by the first author.
The source text of the frequency-only services was transcribed separately and was not part of this review.
Instead, before publication, LLM agents that had not seen the transcribed values read this source text again from the scans. Errors confirmed in the scans were corrected.
Readings that could not be resolved from the scans were checked by the first author in the printed facsimile.
Decisions were recorded in a ledger of \nLedger{} entries. Corrections were made to the processing inputs so that they persist when the dataset is rebuilt.

\section*{Data Records}

The dataset is available on Zenodo under a CC~BY~4.0 license~\cite{dataset}, while the scripts and configuration files in \texttt{examples/} and \texttt{tools/} are released under the MIT License.
The feed version described in this article is \texttt{\feedVersion}.
Table~\ref{tab:package} summarizes the published files.
The dataset includes three main documentation files: \texttt{README.md} (overview and usage terms), \texttt{DETAILS.md} (file descriptions and data conventions), and \texttt{KNOWN\_ISSUES.md} (known limitations).

\begin{figure}[htbp]
\centering
\includegraphics[width=\textwidth]{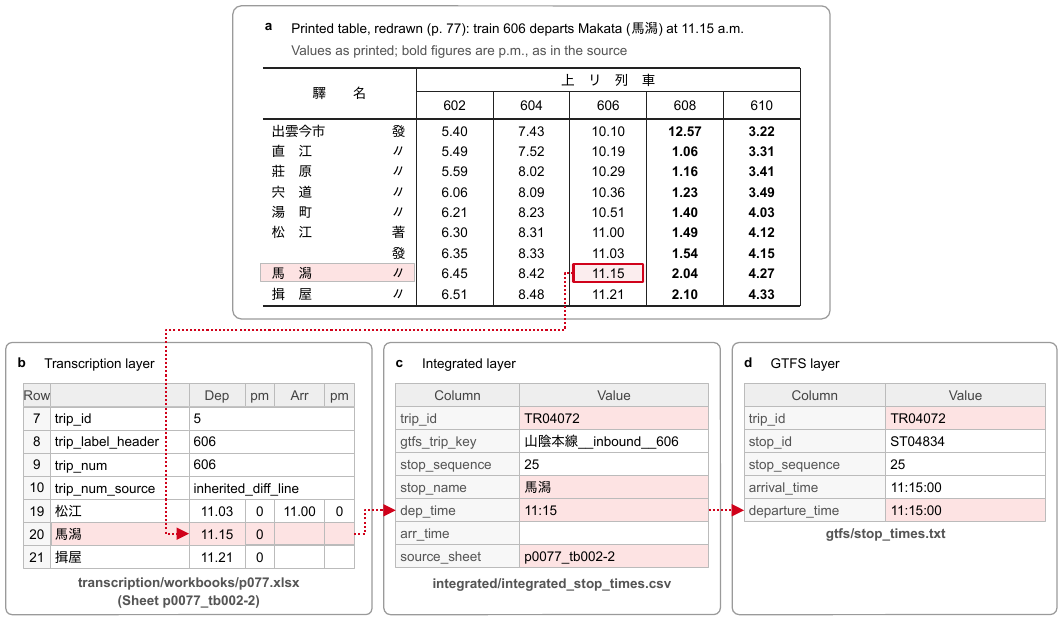}
\caption{Record-level traceability of one printed time. (a) The printed table, redrawn from the page. (b) The transcription workbook. (c) The record in the integrated layer. (d) The stop time in the GTFS feed. Its arrival, not printed, is copied from the departure. The departure is boxed in (a), and the dotted arrows follow it through the layers; shading marks the station, the departure, and the fields that link the records. In (b), \texttt{trip\_id} is the column number in the sheet. In (c) and (d), it is the trip identifier of the GTFS feed.}
\label{fig:traceability}
\end{figure}

Although the scanned timetable pages are not distributed, the dataset preserves links to the original source through the transcription and associated provenance records.
These links let users find the source page, table, and, when available, the exact cell of a published record. Users can then check the record against the 2022 facsimile reprint~\cite{jtb2022}.
Figure~\ref{fig:traceability} illustrates this traceability, following a departure time from the printed timetable through the transcription and integrated records to its GTFS representation.

Table~\ref{tab:schema} explains the fields and special values that the dataset adds to GTFS.
Table~\ref{tab:census} shows how the number of records changes from the source pages to the final GTFS feed.

\begin{table}[htbp]
\centering
\caption{Fields not defined in GTFS, and conventions specific to our dataset.}
\label{tab:schema}
\footnotesize
\begin{tabular}{L{3.6cm}L{6.6cm}L{3.8cm}}
\toprule
Field or value & Meaning & Example \\
\midrule
\texttt{table\_id} & Source sheet: page, table, band, and, where a band is
divided into several sheets, the sheet & \texttt{p0034\_tb001-2-1} \\
\texttt{trip\_num\_source} & How the train number was obtained (five
values; empty for columns without times) &
\texttt{explicit\_header} \\
Empty number vs.\ \texttt{uncertain} & No service in the column vs.\
service without a determinable number & --- \\
Region tag & Suffix that distinguishes station names by the 1925 region, not a region
classification & \emph{Ochiai} $\langle$Karafuto$\rangle$ \\
Times beyond 24:00 & Trips that continue past midnight, counted from the
day of departure & 26:42 \\
\texttt{timepoint} & 1: printed time; 0: computed or template time, or no time (GTFS standard field) & 0 \\
\texttt{*\_time\_system}, \texttt{*\_jst\_offset\_min} & Printed time
system of a stop time and the minutes added to reach Japan time & 60 \\
\texttt{coord\_class} & \texttt{station}, \texttt{place}, or
\texttt{estimated} & \texttt{place} \\
\texttt{physical\_train\_id} & Through train that a trip belongs to & --- \\
Identifiers & Intended to stay stable across versions: \texttt{RT} routes, \texttt{TR}
trips, \texttt{ST} stops, \texttt{PS} parent stations & \texttt{TR00205}
\\
\bottomrule
\end{tabular}
\end{table}

\begin{table}[htbp]
\centering
\caption{Record counts, from source pages to the published feed. The
differences between the integrated records and the printed trips of the
feed are explained in Methods (GTFS representation and derived tables).}
\label{tab:census}
\footnotesize
\begin{tabular}{lr}
\toprule
Stage & Count \\
\midrule
Pages 1--\nPagesTotal{} of the volume & \nPagesTotal{} \\
Pages transcribed (excluding \nMapPages{} map pages) & \nScans{} \\
Transcription workbooks (human / agents) & \nWorkbooks{}
(\nWorkbooksHuman{} / \nWorkbooksAgent{}) \\
Sheets & \nSheets{} \\
Train columns (with times / empty) & \nColumns{} (\nColumnsTimed{} /
\nColumnsEmpty{}) \\
Cells with a time & \nTimeCells{} \\
Integrated records (trips) & \nIntegratedRecords{}
(\nIntegratedTrips{}) \\
GTFS routes & \nRoutes{} \\
GTFS trips (printed / template) & \nTrips{} (\nTripsPrinted{} /
\nTripsTemplate{}) \\
GTFS stops (parent stations) & \nStops{} (\nParentStations{}) \\
GTFS stop times (\texttt{timepoint} 1 / 0) & \nStopTimes{} (\nTimepointOne{} /
\nTimepointZero{}) \\
GTFS frequencies; transfers & \nFrequencies{}; \nTransfers{} \\
\bottomrule
\end{tabular}
\end{table}

\clearpage
\section*{Data Overview}

Figure~\ref{fig:overview} shows the reconstructed transport network of April 1925 and the frequency of scheduled services along each segment.
The \nRoutes{} routes and \nTrips{} trips are assigned to eight historical regions: Japan proper excluding Hokkaido, Hokkaido, Karafuto, Korea, Taiwan, Manchuria, China, and the Russian Far East. Most trips run in Japan proper excluding Hokkaido.
These classifications are provided as a derived table.
Ferry routes are all assigned to Japan proper excluding Hokkaido, wherever their ports lie.
The highest service frequencies occur on urban tramways and electric railways in Tokyo, Osaka, and northern Kyushu.
Most of these services are specified in the source by headways rather than individual departure times.

\section*{Technical Validation}

This section evaluates the technical quality of the published dataset rather than the performance of individual transcribers or transcription methods.
Following the distinction made in historical data rescue~\cite{canada2026}, we distinguish two kinds of checks. \emph{Verification} assesses whether the transcription faithfully reproduces the printed source. \emph{Validation} assesses whether the recorded values are internally consistent and physically plausible.
We first report the automated consistency checks, which address both.
Next, we report verification by human review and a random-sample assessment of the transcription before release. We then report validation by cross-checks with related records, geographical data, and the GTFS feed itself.
Finally, we report tests of the feed with standard transport software.
Residual uncertainty is reported with each of these results.

\subsection*{Automated consistency checks}

The published dataset passed all \nLintItems{} automated consistency checks of the transcription and the integrated records, with no unresolved warnings or failures.
The checks fall into four families.
The \textbf{workbook format} checks (\nFamOneItems{}) examine, for example, the naming of sheets, the metadata rows, the ranges of time values and a.m./p.m.\ indicators, and the form of train numbers.
The \textbf{physical and structural plausibility} checks (\nFamTwoItems{}) test, for example, that times do not run backward within a train column, that speeds implied by the printed mileages and durations stay within limits relative to the other trains, and that tables of opposite directions mirror each other.
The \textbf{cross-sheet comparison} checks (\nFamThreeItems{}) confirm, for example, that the same train printed on different sheets carries the same times.
Finally, the \textbf{integrated output} checks (\nFamFourItems{}) review the records removed or merged during integration and the coverage of the transcription by the integrated records.
Every warning raised during data construction was resolved before publication. When a warning revealed a transcription error, the transcription was corrected. When the flagged value was correct as printed or the warning was a false positive, the warning was entered in the suppression list with its reason.

\subsection*{Human reference verification and correction rates}

\paragraph{Correction rates.}
To quantify the changes made in review, we compared a snapshot of the transcription taken before the first review round with the published transcription.
Of the \nVtwoCurrent{} published time values that could be compared with the initial transcription, \nVtwoWrong{} (\pctVtwoWrong\%) were corrected. A further \nVtwoSpurious{} (\pctVtwoSpurious\%) of the \nVtwoInitial{} values in the initial transcription were removed because the source does not print them at that position.
Of these removed values, \nVtwoRemoved{} are not in the source.
The others are misplaced copies of values that the published transcription holds in an adjacent row or column.
Table~\ref{tab:corrections} also counts these misplaced copies as row or column shifts. Consequently, the percentages in the table add up to slightly more than \pctVtwoWrong\% of the values compared.
The review also corrected \nVtwoStationRenamed{} station names, added \nVtwoRowsAdded{} omitted station rows, and removed \nVtwoRowsRemoved{} spurious rows.

\begin{figure}[htbp]
\centering
\includegraphics[width=88mm]{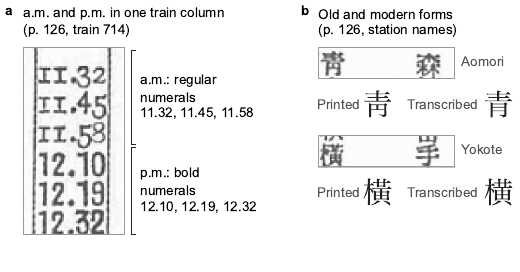}
\caption{Two sources of transcription error on the printed page. (a) Only the weight of the numerals distinguishes a.m.\ from p.m.\ times. (b) Two station names printed in old character forms but transcribed in modern forms.}
\label{fig:errors}
\end{figure}

\paragraph{Types of error.}
Most corrections were a.m./p.m.\ confusions and values placed on the row of another station (Table~\ref{tab:corrections}).
Both types arise from the printed timetable. Times after noon are distinguished only by bold numerals, which can be difficult to identify in the scans (Figure~\ref{fig:errors}a). Overlooking one of the separate arrival and departure rows of a station also shifts the values below it.
Other recurring corrections were interchanged arrival and departure times at terminal stations and misreadings of similar-looking digits, such as 3, 8, and 9.
As in other transcription and extraction datasets~\cite{canada2026,kenya2025}, we report these types together with the share of values changed in review.

\begin{table}[htbp]
\centering
\caption{Types of corrections to time values between the initial and the published transcription. Shares are of the \nVtwoCorrected{} classified changes and of the \nVtwoCurrent{} published time values compared.}
\label{tab:corrections}
\footnotesize
\begin{tabular}{lrrr}
\toprule
Type & Values & Share of corrections (\%) & Share of values compared (\%) \\
\midrule
a.m./p.m.\ confusion & \nVtwoPm{} & \pctVtwoPm & \pctVtwoPmOfCurrent \\
Value on the row of another station & \nVtwoRowShift{} & \pctVtwoRowShift
& \pctVtwoRowShiftOfCurrent \\
Arrival and departure interchanged & \nVtwoArrDep{} & \pctVtwoArrDep &
\pctVtwoArrDepOfCurrent \\
Omitted value added & \nVtwoAdded{} & \pctVtwoAdded & \pctVtwoAddedOfCurrent \\
Single digit misread & \nVtwoDigit{} & \pctVtwoDigit & \pctVtwoDigitOfCurrent \\
Value not in the source removed & \nVtwoRemoved{} & \pctVtwoRemoved &
--- \\
Other difference & \nVtwoOther{} & \pctVtwoOther & \pctVtwoOtherOfCurrent \\
Value in the column of another train & \nVtwoColShift{} &
\pctVtwoColShift & \pctVtwoColShiftOfCurrent \\
\bottomrule
\end{tabular}
\end{table}

\subsection*{Accuracy assessment of the transcription before release}

\paragraph{Sampling and verification procedure.}
The correction rates measure changes made during review, not the accuracy of the published transcription. We therefore assessed the transcription on a random sample drawn shortly before publication.
We randomly selected \nAuditFiles{} of the \nWorkbooks{} workbooks, including \nAuditFilesHuman{} initially transcribed by the human transcriber.
Within each selected workbook, we sampled cells with a time, empty cells of train columns, station names, and column headers. We took a fixed number of each type, or all of them when a workbook had fewer, yielding \nAuditItems{} items in total.
Ten LLM agents that had not participated in the transcription or its review read the sampled items from the source scans without seeing the transcription.
A separate agent, which could also see the transcription, examined the \nAuditAdjudicated{} items whose reading differed from the transcription or was uncertain. It used the scans, repeated printings of the same train, running times of neighboring trains, and the first author's earlier readings of the printed facsimile.
The first author additionally examined the station names that remained unresolved.

\paragraph{Results.}
Table~\ref{tab:audit} summarizes the discrepancies with the source.
Of the \nAuditT{} sampled cells with a time, \nAuditTErr{} differed from the source, a discrepancy rate of \pctAuditT\% (exact binomial 95\% confidence interval \ciAuditTLo--\ciAuditTHi\%).
The confidence interval assumes that the sampled cells are independent. However, because we sampled cells within only \nAuditFiles{} workbooks, errors could be clustered within a workbook. The actual uncertainty may therefore be greater.
No omitted printed times were found among the \nAuditE{} sampled empty cells, and all \nAuditH{} column headers agreed with the source.
The \nAuditNErr{} discrepancies among the sampled station names are modern character forms used where the source prints the old form: \jp{青森} for \jp{靑森} (Aomori) and \jp{横手} for \jp{橫手} (Yokote), shown in Figure~\ref{fig:errors}b.
The two forms differ in one or two strokes, which the scans do not resolve in small type. They are unified during stop-name normalization (Methods).
The discrepant cell with a time, and an adjacent cell of the same train column that was also wrong, were corrected before publication.
The two station names were left as transcribed, and other occurrences of these two characters in their modern forms may remain in the transcription.

\paragraph{Check for shared reading errors.}
Because LLM agents helped both transcribe and verify the data, the two stages might share some of the same reading mistakes.
The first author therefore independently read \nAuditAuthor{} randomly selected cells with a time on which the transcription and verification readers agreed, using the scans and without seeing either reading.
All \nAuditAuthorAgree{} values agreed with the published transcription. A sample of this size, however, can detect only frequent shared errors.

\begin{table}[htbp]
\centering
\caption{Accuracy assessment of the transcription before release, based on a random sample.}
\label{tab:audit}
\footnotesize
\begin{tabular}{lrrr}
\toprule
Item & Items & Discrepancies & Discrepancy rate (\%) \\
\midrule
Cell with a time & \nAuditT{} & \nAuditTErr{} & \pctAuditT \\
Empty cell of a train column & \nAuditE{} & \nAuditEErr{} & \pctAuditE \\
Station name & \nAuditN{} & \nAuditNErr{} & \pctAuditN \\
Column header & \nAuditH{} & \nAuditHErr{} & \pctAuditH \\
\bottomrule
\end{tabular}
\end{table}

\subsection*{Cross-checks using related records and geographical data}

\paragraph{Mileages and speeds.}
Travel speeds calculated from the printed mileages were checked as part of the automated consistency checks.
Because the mileages were transcribed separately from the same volume, this check tests whether the mileages and times are plausible together. It does not verify the transcription against an independent source.

\paragraph{Repeated printings.}
Trains appearing in multiple tables were compared stop by stop, and all discrepancies were checked against the source scans.
We also compared every transcribed station-time value with the GTFS feed and the table of single-stop trips, regardless of train number or line.
Of these values, \nValuesNotInFeed{} were found in neither: \nValuesNotInFeedAlias{} correspond to stations on the Peking--Hankow line whose names differ between joint and detailed tables, and the remaining \nValuesNotInFeedConflict{} are times that the source prints differently for the same train and stop on different pages. For each of these times, the feed retains one of the printed values.
These differences originate from the printed source.

\paragraph{Coordinates.}
We checked the assigned coordinates against their cited sources and compared straight-line distances between neighboring stops with the printed mileages.
Of the \nSegmentsChecked{} segments, \nSegmentsLong{} were longer than their printed mileages by both more than 15\% and more than 0.3\,km.
Of these, \nSegmentsLongPlace{} involve at least one stop classified as \texttt{place} or \texttt{estimated}, and \nSegmentsLongStation{} connect two \texttt{station} stops.
A straight line between two correctly placed stops cannot be longer than the track between them. The segments between two \texttt{station} stops may therefore indicate a misprinted mileage, a move of a station after 1925 that the sources do not record, or an error in a station coordinate.

\subsection*{Internal consistency checks of the GTFS feed}

The GTFS feed contains no negative time values or time reversals within individual trips, and every stop has coordinates.
A coastline check flagged \nOffshore{} stations as potentially offshore, but all are located along the shoreline.
We attribute these flags to the limited resolution of the coastline data (Natural Earth, 1:10 million)~\cite{naturalearth}.

\subsection*{Standards and practical use}

\paragraph{GTFS validation and compatibility.}
The MobilityData GTFS Validator v\verValidator~\cite{validator} reported \nValidatorErrors{} errors and \nValidatorWarnings{} warnings. We examined the warnings and found that all of them stem from properties of the historical feed rather than from defects.
The warnings concern historical service dates, a capitalization check designed for Latin script, an inapplicable optional field, and line names preserved from the original timetable.
The feed variant using the operating days printed in the source also passed validation without errors.
In addition, gtfs-kit \verGtfsKit{}~\cite{gtfskit} read all GTFS files, and partridge \verPartridge{}~\cite{partridge} loaded the feed for its busiest service date.

\paragraph{Journey-planning tests across implementations.}
We tested the feed for journey planning in three ways.
First, the journey planner of our code repository (the repository planner) found a journey for \nRqSearchesFound{} of \nRqSearches{} test queries. It searches the route-search network.
Every itinerary returned was valid (each leg runs forward along one trip between stops with times, consecutive legs meet at the same station, and no leg departs before the previous one arrives). All \nRqExpectations{} queries with known answers also gave the expected results.
Second, an independent implementation (pyraptor~\cite{pyraptor}) of the RAPTOR algorithm~\cite{raptor} agreed with the repository planner on all \nPyraptorFixed{} fixed queries.
Of \nPyraptorSample{} random queries, \nPyraptorMatch{} produced matching results, and neither implementation found a journey for \nPyraptorNoRoute{}. The remaining \nPyraptorDiffer{} reached a search limit of one implementation (10 boardings and seven days for pyraptor in the comparison, 10 transfers for the repository planner).
Apart from these limits, the repository planner never missed an earlier arrival found by pyraptor.
Third, we compared OpenTripPlanner \verOtp~\cite{otp}, an existing GTFS-based journey planner, with the example planner included in the dataset. The example planner gives the same earliest arrivals as the repository planner except where the repository planner reaches its transfer limit.
In the comparison, each query used a six-hour search window and listed all itineraries. With the configuration provided in the dataset, OpenTripPlanner and the example planner agreed on the earliest arrival, or on finding no journey, for \nOtpMatchProvided{} (\pctOtpMatchProvided\%) of \nOtpSearches{} queries. With OpenTripPlanner's default settings plus the two required ones (the 1925 service period and a longer maximum journey duration), they agreed for \nOtpMatchDefault{} (\pctOtpMatchDefault\%).
As a diagnostic test, we changed the feed so that all frequency-based trips run at exact times. The agreement then rose to \nOtpMatchAligned{} (\pctOtpMatchAligned\%).
The remaining differences were traced to routing assumptions. For example, OpenTripPlanner uses straight-line walking connections and assumes that travelers wait a full headway for a frequency-based service.

\section*{Data Availability}

The \emph{Japan1925-GTFS} dataset is publicly available on Zenodo under a CC~BY~4.0 license (\url{https://doi.org/10.5281/zenodo.23200420})~\cite{dataset}.
The dataset includes the GTFS feed (\texttt{gtfs/}), derived tables (\texttt{extras/}), source transcriptions (\texttt{transcription/}), and normalized service records (\texttt{integrated/}).
The contents of these files are described in the Data Records section (Table~\ref{tab:package}).

\section*{Code Availability}

The processing code is available on GitHub at \url{https://github.com/NAIST-geo-and-lang/japan1925-gtfs} under the MIT License, with an archived release on Zenodo (\url{https://doi.org/10.5281/zenodo.24000582})~\cite{code}.
The repository also includes manually curated reference tables, such as train-renumbering and time-system conversion rules, which are licensed under CC~BY~4.0 like the dataset.
The repository includes code for reading the workbooks, integrating the records, generating the GTFS feed, assigning coordinates, assembling the published files, and testing journey planning.
The published dataset can be rebuilt from the transcription workbooks by running these steps in order: read the workbooks, integrate the records, generate the GTFS feed with coordinates, and assemble the published files.
In our reproduction test, all published files other than the transcription workbooks were identical byte for byte. The workbooks contained the same sheets and cell values, although their files were not byte-for-byte identical.
Instructions for reproducing the dataset, with the versions of the software used, are provided in the repository.

\section*{Acknowledgements}
We acknowledge the use of large language model agents, operated through Claude Code (Anthropic), in drafting and editing this manuscript.
The authors reviewed all text and take full responsibility for it.

\section*{Funding}
This work was supported by JSPS KAKENHI Grant Number JP26H02537.

\end{document}